\documentclass[runningheads]{llncs}
\usepackage{float}
\usepackage{tabularx}
\usepackage{algorithm}
\usepackage{algpseudocode}
\usepackage{amsmath}
\usepackage[T1]{fontenc}
\usepackage{graphicx}
\usepackage{booktabs}
\usepackage{multirow}
\usepackage{placeins}
\usepackage[capitalise,noabbrev]{cleveref}
\AtBeginDocument{\providecommand{\doi}[1]{}\renewcommand{\doi}[1]{}}
\begin{document}
\title{GenZ: Universal Compression of FASTA, FASTQ, and FASTR representations}
\titlerunning{GenZ}
\author{%
  Anushka Ravishankar Venkatdas\textsuperscript{1,*}, Adrian Tkachenko\textsuperscript{1,*}, Allison Kim\textsuperscript{2}, \\Aman Syed\textsuperscript{2}, Farah Silk\textsuperscript{2}, Jood Jumah\textsuperscript{2}, Isaiah Bryant\textsuperscript{1}, Mohammed Alser\textsuperscript{1}\\
}
\authorrunning{Venkatdas and Tkachenko et al.}

\institute{
Department of Computer Science, Georgia State University, Atlanta, USA\\
%\email\{\textbf{anushkarv1951@gmail.com, adrianjtkachenko@gmail.com, isaiah0377@gmail.com, malser@gsu.edu}\}
\and
ALSER Lab, Computational Life Sciences, Georgia State University, Atlanta, USA\\
*Joint first author
%\email\{\textbf{alleykim0722@gmail.com, amansyedcs@gmail.com, farah.selek@gmail.com,  jjumah@andrew.cmu.edu}\}
}

\maketitle           % typeset the header of the contribution
\begin{abstract}
Many modern genomic compressors, including recent tools, restrict their alphabet to ACGT or ACGTN, silently discarding the full IUPAC nucleotide code and risking data loss across genomic pipelines. 
We present \textbf{GenZ}, a universal preprocessing and compression framework that solves this problem without modifying any existing tool, operating in two complementary modes.
In \emph{encoding mode}, GenZ rewrites FASTA or FASTQ files into a standard ACGTN-only representation by extracting non-ACGTN bases and quality scores into a compact, reversible tag in the header, producing fully valid output that any existing compressor can process directly; GenZ then restores the original file exactly after decompression, including every IUPAC code, soft-masked region, and line layout.
In \emph{compression mode}, GenZ is a standalone lossless compressor that packs ACGT bases at two bits per base while independently encoding case, IUPAC exceptions, and line structure, processing blocks in parallel through a reader--worker--writer pipeline with deterministic output regardless of thread count.
Evaluated on 3 reference genomes and 6 FASTQ datasets at five IUPAC rates (0–20\%), across five FASTA compressors 
(pigz, NAF, FFC, JARVIS3, and Spring), five FASTQ compressors (pigz, RENANO, Spring, 
LEON, and CoLoRd), and FASTR, GenZ converts all lossy cases produced by five tools into 
fully lossless round trips, with at most 13\% overhead to the downstream tool's runtime 
and at most 2.3\% reduction in compression ratio. In standalone compression mode, GenZ 
achieves ratios of up to 4.26 on FASTA and 8.95 on FASTQ; applying pigz as a secondary 
stage on the binary output improves ratios to 4.56 and 10.20, up to 37x faster than 
running pigz directly on the original FASTA and up to 7.5x faster on FASTQ.
\\GenZ is available at: https://github.com/ALSER-Lab/GenZ

\end{abstract}

\section{Introduction}

The rapid advancement of genome sequencing technologies has made sequencing a central tool in biomedical and biological research. The scale at which sequencing data is now produced and shared is staggering, with institutions collectively spending millions of dollars managing storage and transfer of hundreds of terabytes generated every day. An even greater volume, spanning hundreds of petabytes, sits in public repositories such as NCBI SRA and EMBL-EBI ENA, and the amount continues to climb. Sequencing reads and assemblies are commonly stored in a range of file formats, among them FASTQ, FASTA, FASTR~\cite{tkachenko2026fastrnew}, and SAM. The resulting files are typically large, often reaching tens to hundreds of gigabytes in size per sample, as seen for instance in SRA samples such as SRR37662767 and SRR36475960. One practical approach to alleviating this storage and transfer burden is compression. Numerous compression tools have been developed that are capable of reducing file sizes by an order of magnitude. These tools, however, present different tradeoffs across key performance dimensions. Compression speed varies considerably, with tools such as CoLoRd~\cite{kokot2022colord}, xz~\cite{collin_xz_utils}, pigz~\cite{pigz}, and gzip among the slowest and RENANO~\cite{dufort_y_alvarez_renano_2021} among the fastest. Compression ratio also differs, with tools such as CoLoRd achieving particularly high levels of size reduction, while gzip offers comparatively modest size reduction. Decompression speed is another axis of variation, where tools such as BAM and SPRING are notably slow to decompress. Despite these alternatives, gzip remains the industry standard and is widely adopted in genomic workflows.

Beyond their differences in compression performance, however, these tools share a more fundamental limitation in how they handle the full range of characters found in genomic sequence data. The nucleotide alphabet used in genomic sequence data extends beyond the four canonical bases in DNA (ACGT) or RNA (ACGU), which were formalized as single-letter codes in 1970. As genome sequencing advanced, the alphabet was extended in 1985 to a 15-character code system, known as the International Union of Pure and Applied Chemistry (IUPAC) nucleotide code. This allows a single character to represent uncertainty or multiplicity at a given sequence position, and is widely used in genome assembly, primer design, restriction enzyme recognition, and the representation of polymorphic sites. The IUPAC code may continue to expand, further broadening the character set that genomic tools must handle~\cite{johnson2010extended}. Despite their biological relevance, non-ACGTU IUPAC characters pose a significant challenge for existing compression tools. Most tools, including recent ones such as SPRING, CoLoRd~\cite{kokot2022colord}, and RENANO, do not support the full IUPAC alphabet in FASTA, FASTQ, and FASTR files. This limitation is not confined to recent tools; older compressors such as BIND~\cite{bose_bind_2012}, DNACompress~\cite{chen_dnacompress_2002}, GenCompress~\cite{chen_gencompress_1999}, and BioCompress~\cite{grumbach_biocompress2_1994} restrict their alphabet entirely to only ACGT or at most ACGTN. Most of these tools either crash upon encountering or silently discard unsupported characters.

Various workarounds have been proposed to address this gap, but none offer a complete solution. A common approach is to fall back on general purpose compression tools such as gzip, which are indifferent to sequence content and losslessly handle any character, but at the cost of sequence-aware compression efficiency. sqzlib takes a lossy approach by explicitly converting all non-ACGT IUPAC characters into N during encoding, sacrificing ambiguity information for compatibility. MFCompress~\cite{pinho_mfcompress_2014} and DELIMINATE~\cite{mohammed_deliminate_2012} take a more principled approach by extracting non-ACGT characters from \emph{only} FASTA files into a separate stream and compressing it independently, preserving the information while sidestepping alphabet restrictions. However, both tools show slower compression and decompression performance compared to gzip. GeneSqueeze~\cite{nazari_genesqueeze_2025} addresses IUPAC support more directly, offering lossless compression of both FASTQ and FASTA files while retaining IUPAC codes, but does so only as a patch specific to the SPRING tool and introduces large processing time overhead (15$\times$ and 100$\times$ slower compression and decompression, respectively) compared to SPRING. A recent file format called FASTR~\cite{tkachenko2026fastr}, which improves the storage size, read, write, parse, and compression of FASTQ data, also does not support the complete IUPAC code. Losing IUPAC ambiguity information has measurable consequences across genomic analyses. In clinical genomics, aligning short reads to IUPAC consensus references improved SNV recall by 3.1\%--3.9\% and INDEL recall by 4.5\%--5.8\% in low-mappability regions and segmental duplications, the regions where missed variants carry the greatest diagnostic consequence~\cite{saidin2026iupac}.

Our \textbf{goal} is to address this gap by providing a universal solution that preserves the correctness and format requirements of FASTA, FASTQ, and FASTR representations, ensuring full and lossless support for the complete IUPAC nucleotide alphabet and its potential future extensions. To this end, we introduce \textbf{\textit{GenZ}}, an efficient method that processes all three representations and enables them to be losslessly compressed by modern compression tools even if those tools do not support the IUPAC code. GenZ is built around three key ideas. First, GenZ observes that non-ACGT characters represent a small and diminishing fraction of genomic sequence data. In the human GRCh38 reference assembly, for example, only 5.3\% of bases are marked as N, down from 7.7\% in GRCh37, reflecting improvements in sequencing technology that continue to resolve previously unsequenced regions such as centromeres, telomeres, and scaffold gaps~\cite{zheng2017alignment,nurk2022complete}. Even in the most ambiguous cases, submission standards enforced by major repositories such as NCBI SRA require that ambiguous bases do not exceed 50\% of total bases in a submitted file~\cite{NCBI_SRA_Standards_2026}. Based on this observation, GenZ separates non-ACGT characters from the dominant ACGT base stream and handles them independently, rather than attempting to encode the full IUPAC alphabet uniformly. This separation is key: by isolating the minority of ambiguous characters, GenZ empowers all existing and future compression tools to handle the full IUPAC alphabet without any modification, since these tools only ever see the standard ACGT bases. Second, GenZ preserves the exact structure of FASTA, FASTQ, and FASTR file formats in its encoding mode output, so that the full ecosystem of existing compression and analysis tools can be applied directly to the output without any changes. Third, when format preservation is not required, GenZ observes that the same separation principle enables a purpose-built binary encoding that significantly outperforms general-purpose tools. GenZ exploits the statistical structure of genomic sequence data by compressing the ACGT base stream using two-bit encoding, quality scores using run-length encoding, and read headers using differential encoding, while continuing to handle the full IUPAC alphabet losslessly.

\section{Methodology}

\begin{figure}[!t]
  \centering
  \includegraphics[width=\textwidth]{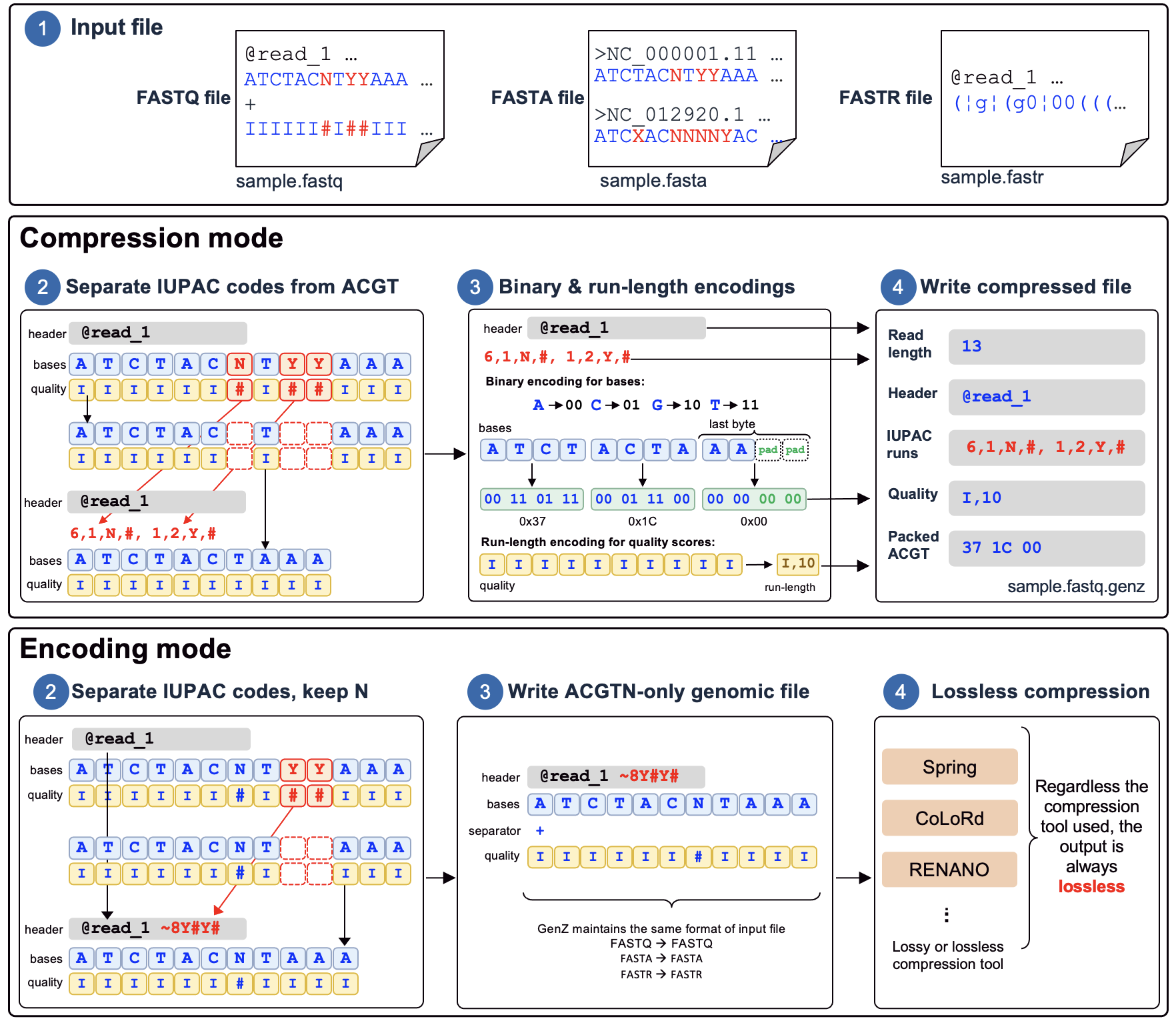}
  \caption{Overview of GenZ. (1)~GenZ accepts FASTQ, FASTA, and FASTR files. In compression mode, GenZ (2)~separates IUPAC codes (including N) from the ACGT bases, (3)~packs the bases into two bits and run-length encodes the quality scores, and (4)~writes a binary .genz file. In encoding mode, GenZ (2)~separates IUPAC codes other than N, recording them in the header, (3)~writes an ACGTN-only file in the input's format, and (4)~any existing compression tool then compresses it losslessly.}
  \label{fig:overview}
\end{figure}

GenZ accepts two input file formats: FASTA and FASTQ. Since FASTR is built on top of FASTQ, GenZ also enables FASTR files to support the full IUPAC character set through the same mechanisms applied to FASTQ. GenZ operates in two processing modes driven by different use cases (\cref{fig:overview}).

Encoding mode aims to maintain interoperability with existing tools. GenZ transforms the input file into a standard FASTA or FASTQ file whose sequence lines are restricted to ACGTN characters, while preserving all extracted information in the header lines of the corresponding records. This allows any existing downstream compression tool to process the output directly without modification, extending IUPAC support to tools that would otherwise reject or silently corrupt ambiguity characters.

Compression mode aims to achieve space-efficient storage. GenZ applies a purpose-built binary encoding that exploits the structure of genomic sequence data to achieve compact storage. Non-ACGT characters including N are separated from the sequence and stored in a dedicated exception section, while the remaining ACGT bases are packed using a two-bit representation that reduces the storage cost of the base stream by a factor of four compared to raw ASCII. FASTQ quality scores and read headers are further compressed using representations tailored to their statistical structure. The output is a binary .genz file that can be decompressed to recover the original input byte for byte.

\subsection{Input Processing and Parallelization}

Modern genomic files can reach hundreds of gigabytes, making sequential single-threaded processing a practical bottleneck. GenZ addresses this by organizing the input into fixed-size blocks processed through a reader-worker-writer pipeline. A single reader thread reads the input sequentially and places blocks into a ring of reusable job slots. A pool of worker threads processes these blocks concurrently, with each idle worker taking the next available job, and a dedicated writer thread writes completed blocks to the output in their original order. FASTQ blocks are aligned to complete records to avoid splitting a read across two blocks. The pipeline produces identical output regardless of the number of threads, ensuring reproducibility.

\subsection{Separating Standard and Ambiguous Bases}

The core challenge in supporting the full IUPAC alphabet is that existing compact representations of nucleotide sequences, including two-bit encoding, are defined only over ACGT. GenZ addresses this by separating the sequence into a standard component that can be encoded compactly and an exception component that records everything else, so that the two can be recombined exactly during decompression.

The separation threshold differs between modes because the two modes serve different purposes. In encoding mode, N is retained in the sequence line alongside ACGT because most downstream tools that accept ACGTN-restricted input handle N natively. Only extended IUPAC ambiguity codes beyond N are extracted. In compression mode, N is also extracted, since the two-bit encoder operates strictly over ACGT and treating N as an exception allows it to be stored more compactly alongside other ambiguity codes rather than occupying a fifth symbol in the base alphabet.

In both modes, each extracted character is recorded with its identity, its position relative to the previous extracted character, and its run length. For FASTQ files, the quality score paired with each removed base is recorded alongside it in the same exception entry, since discarding quality scores would make the transformation lossy. Consecutive positions sharing both the same base character and the same quality score are collapsed into a single run entry to reduce redundancy. For FASTA files, lowercase soft-masked bases present a separate concern: they carry biological meaning and must be preserved, but they are not exceptions in the IUPAC sense. Their positions are therefore recorded separately as run-length encoded case transition offsets, keeping the exception stream free of case information.

\subsection{Compression and Block Frame Format}

With the exception and case information recorded separately, the filtered ACGT sequence can be encoded using a two-bit representation, where A is mapped to 00, C to 01, G to 10, and T to 11, packing four bases into a single byte and reducing the base stream to one quarter of its original ASCII size. This reduction is the primary source of compression gain for FASTA files, where the base stream dominates file size.

For FASTQ files, the quality score stream is typically as large as the base stream and must also be compressed. Quality scores of retained bases are compressed using run-length encoding, which is effective because sequencing instruments frequently produce runs of identical quality values, particularly at read boundaries and in low-complexity regions. Read lengths must also be recorded explicitly because the base and quality streams are stored as flat arrays with no per-record delimiters; without length information the decompressor cannot reconstruct individual records. Since reads within a block commonly share the same length, consecutive reads of equal length are collapsed into a single (length, count) pair, reducing the length table to a small fraction of the block. Read headers, which in typical sequencing data share a common prefix with only small numeric fields changing between reads, are compressed differentially by tokenizing each header into runs of digits and non-digits and encoding each token against the corresponding token of the previous header. Unchanged tokens are omitted, and numeric tokens are stored as a zigzag varint difference. Headers that do not share the same token structure as the previous one are stored verbatim.

The packed bases, exception records, case run-length data, and for FASTQ the compressed quality scores and header metadata, are assembled into a binary block frame with a fixed-size header storing the frame type, payload length, and original unpacked length. A block whose compressed representation would not be smaller than the original, such as a heavily ambiguous or protein sequence, is stored verbatim within its frame, ensuring that GenZ never inflates its input.

\subsection{Decompression and IUPAC Restoration}

Decompression mirrors compression in structure, using the same reader-worker-writer pipeline to reconstruct blocks concurrently while preserving output order. For each block frame, the decompressor reads the frame header to determine how the block was stored. Verbatim blocks are copied directly to the output. For encoded blocks, the two-bit packed base stream is unpacked to recover the ACGT sequence, after which the case run-length records are applied to restore lowercase soft-masked bases. The exception records are then used to reinsert every extracted character, including N in compression mode, at its exact original position. The original line layout is used to reproduce line breaks exactly, ensuring the output is identical to the original input byte for byte. An end record at the close of the compressed file records the total original size, residue count, record count, and block count.

\subsection{Output Processing}

The output format reflects the design goal of each mode. In encoding mode, the output is a standard FASTA or FASTQ file compatible with any existing tool, making it immediately usable without any changes to downstream pipelines. The extracted non-ACGTN information is carried invisibly in the header lines and can be recovered at any time by running the corresponding decoding command. In compression mode, the output is a self-contained binary .genz file that encodes all sequence, ambiguity, quality, and layout information needed for exact reconstruction. The same applies to FASTR files, which are processed identically to FASTQ throughout both modes.

% Generated by scripts/make_tables.py from results/final/results.csv -- do not edit by hand.
% Float placement for the supplementary results (could move to the preamble).
\renewcommand{\topfraction}{0.95}
\renewcommand{\bottomfraction}{0.95}
\renewcommand{\textfraction}{0.05}
\renewcommand{\floatpagefraction}{0.80}
\setcounter{topnumber}{4}
\setcounter{bottomnumber}{3}
\setcounter{totalnumber}{8}
\setlength{\floatsep}{8pt plus 2pt minus 2pt}
\setlength{\textfloatsep}{8pt plus 2pt minus 2pt}
\setlength{\intextsep}{8pt plus 2pt minus 2pt}
\setlength{\abovecaptionskip}{4pt}
\setlength{\belowcaptionskip}{0pt}
\makeatletter
\setlength{\@fptop}{0pt}\setlength{\@fpsep}{8pt plus 2pt}\setlength{\@fpbot}{0pt plus 1fil}
\makeatother
\raggedbottom

% ===========================================================================
\section{Results}
\label{sec:results}
% ===========================================================================

We evaluate GenZ as a preprocessing step applied before existing compression tools: the general-purpose tool pigz~\cite{pigz} (run at its highest compression level, \texttt{-9}, throughout); the FASTA tools NAF~\cite{naf}, FFC~\cite{ffc}, and JARVIS3~\cite{jarvis3}; and the FASTQ tools ReNANO~\cite{dufort_y_alvarez_renano_2021}, SPRING~\cite{spring}, FASTR~\cite{tkachenko2026fastr}, LEON~\cite{benoit_leon_2015}, and CoLoRd~\cite{kokot2022colord}. We run each tool on the input file and on the output of GenZ encoding, and also evaluate GenZ compression followed by pigz (GenZ+pigz). We measure output size, execution time, and peak memory, and compare every decompressed file with the input byte for byte. After GenZ encoding, the output size includes the tags file compressed with pigz, and the time includes GenZ encoding, tags compression, and decoding. We use 16 cores of a 2.5\,GHz AMD EPYC 7V13 64-core CPU and 62\,GB of RAM. All tools use 16 threads, SPRING uses -l except on the Illumina sets (short-read mode), FASTR (fastrgz) uses mode~1 without header compression, LEON uses -lossless -abundance~2, and CoLoRd 1.2.1 uses -q~org, built with our fix for a thread race (reported upstream). SPRING's default short-read mode is lossy for IUPAC codes, so to compress the FASTA genomes we run SPRING in long-read mode (\texttt{-l}). Each measurement is a single run; all command lines are available on GitHub.

\subsection*{Evaluated Datasets}
\label{sec:datasets}

We use three real FASTA genomes and six real FASTQ read sets from NCBI (\cref{tab:datasets}); At and Hs are soft-masked. As real files contain very few IUPAC codes, we also generate four copies of each dataset in which 2\%, 5\%, 10\%, and 20\% of the sequence characters are replaced at random positions by random IUPAC codes (R, Y, S, W, K, M, B, D, H, V, N), using a script with a fixed seed; headers and qualities are unchanged. These rates far exceed real data and serve as a stress test.

\begin{table}[!htbp]
  \centering
  \setlength{\tabcolsep}{3pt}\footnotesize
  \caption{Datasets and the codes used in the following tables. The first three are FASTA genomes and the last six FASTQ read sets. N and IUPAC are percentages of all sequence characters (headers and quality lines excluded) in the original files; IUPAC counts the ambiguity codes other than N (B, D, H, K, M, R, S, V, W, Y), in either case: 469 in At and 103 in Hs.}
  \label{tab:datasets}
  \begin{tabular*}{\textwidth}{@{\extracolsep{\fill}}lllrrrr@{}}
    \toprule
    Code & Dataset & Description & Size & \begin{tabular}[b]{@{}r@{}}Reads\\(M)\end{tabular} & \begin{tabular}[b]{@{}r@{}}N\\(\%)\end{tabular} & \begin{tabular}[b]{@{}r@{}}IUPAC\\(\%)\end{tabular} \\
    \midrule
    At & \emph{A.\ thaliana} & reference, soft-masked & 121\,MB & --- & 0.16 & $<$0.001 \\
    Dm & \emph{D.\ melanogaster} & reference genome & 139\,MB & --- & 0.36 & 0 \\
    Hs & \emph{H.\ sapiens} & GRCh38.p14, soft-masked & 3.34\,GB & --- & 4.90 & $<$0.001 \\
    \midrule
    IL-1 & SRR37749835 & MiSeq, \emph{C.\ auris} & 1.12\,GB & 1.85 & 0.04 & 0 \\
    HF-1 & ERR13491966 & HiFi Revio, \emph{H.\ sapiens} & 5.98\,GB & 0.13 & 0 & 0 \\
    ONT-1 & SRR33464820 & PromethION, \emph{H.\ sapiens} & 8.01\,GB & 0.18 & 0 & 0 \\
    IL-2 & ERR15909551 & NextSeq 2000, \emph{H.\ sapiens} & 17.29\,GB & 44.20 & 0.02 & 0 \\
    ONT-2 & SRR37324004 & PromethION, \emph{H.\ sapiens} & 44.32\,GB & 1.20 & 0 & 0 \\
    HF-2 & SRR37629892 & HiFi Sequel II, \emph{C.\ sativa} & 129.06\,GB & 4.08 & 0 & 0 \\
    \bottomrule
  \end{tabular*}
\end{table}

\subsection*{GenZ Makes Existing Tools Lossless}
\label{sec:lossless}

\begin{table}[!htbp]
  \centering
  \setlength{\tabcolsep}{4pt}\footnotesize\renewcommand{\arraystretch}{0.93}
  \caption{Lossless round trips of existing tools on their own and after GenZ encoding (the tool compresses and decompresses the ACGTN output of GenZ encoding, then GenZ decoding restores the file). Each cell counts the runs, over the shown datasets (LEON did not finish two runs on HF-2, counted as not restored) and the four IUPAC rates, that restore the input. Spring and LEON write `+' lines without the repeated read header, and FASTR stores one quality value for all N bases; neither is counted as data loss (byte for byte, FASTR after GenZ restores 4 of 24 IUPAC copies). No run after GenZ encoding failed.}
  \label{tab:lossless}
  \begin{tabular}{@{}lrr@{\hspace{10pt}}lrr@{}}
    \toprule
    \multicolumn{3}{c}{\textbf{FASTA}} & \multicolumn{3}{c}{\textbf{FASTQ}} \\
    \cmidrule(r{4pt}){1-3}\cmidrule(l{4pt}){4-6}
    \textbf{Tool} & \textbf{Alone} & \textbf{After GenZ} &
    \textbf{Tool} & \textbf{Alone} & \textbf{After GenZ} \\
    \midrule
    pigz    & 12/12 & 12/12 & pigz   & 24/24 & 24/24 \\
    NAF     & 12/12 & 12/12 & RENANO & 0/24  & 24/24 \\
    FFC     & 12/12 & 12/12 & FASTR  & 0/24  & 24/24 \\
    JARVIS3 & 12/12 & 12/12 & Spring & 16/24 & 24/24 \\
    Spring  & 12/12 & 12/12 & LEON   & 0/24  & 22/24 \\
            &       &       & CoLoRd & 0/24  & 24/24 \\
    \bottomrule
  \end{tabular}
\end{table}
\begin{figure}[!t]
  \centering
  \includegraphics[width=\textwidth]{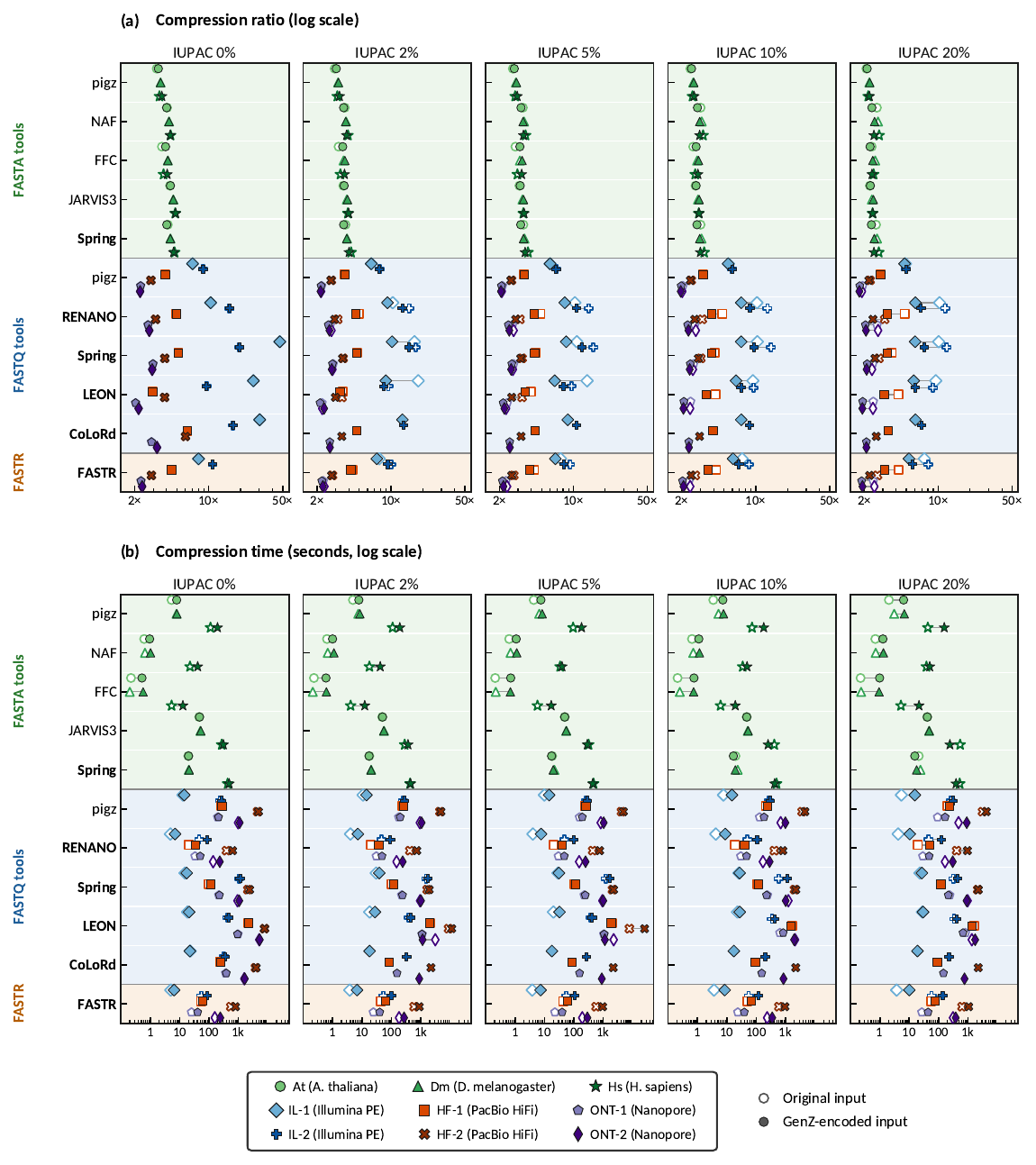}
  \caption{Compression ratio (a) and compression time (b) of each tool on the original file (hollow markers) and on the GenZ-encoded file (filled markers) at IUPAC rates 0--20\%, on log scales. Where the two values nearly match, the filled marker hides the hollow one; CoLoRd fails on the original IUPAC copies, so only its GenZ-encoded results appear at 2--20\%. LEON has no HF-2 points at 10--20\% (runs not finished). Tools are grouped into FASTA tools, FASTQ tools, and FASTR; pigz and SPRING appear in both of the first two groups. Tools in bold lose or reject IUPAC codes when run on their own (\cref{tab:lossless}); SPRING is in bold in both groups because its default short-read mode alters them.}
  \label{fig:iupac_all}
\end{figure}
Based on \cref{tab:lossless}, we make three key observations. 1)~On the IUPAC copies, pigz and the FASTA compression tools remain lossless, but the FASTQ-specialized tools do not: ReNANO restores 0 of 24 FASTQ copies, FASTR 0 of 24, SPRING 16 of 24, LEON 0 of 24, and CoLoRd 0 of 24. ReNANO and LEON replace every IUPAC code with an A, FASTR cannot represent IUPAC codes at all, short-read SPRING alters them, and CoLoRd rejects them. 2)~After GenZ encoding, ReNANO restores 24 of 24 copies, FASTR 24 of 24, SPRING 24 of 24, LEON 22 of 24, and CoLoRd 24 of 24, at every IUPAC rate. 3)~GenZ encoding never breaks a tool that is already lossless: every FASTA tool and pigz remain lossless after GenZ encoding on all files.

We conclude that GenZ makes any existing compression tool lossless on data with IUPAC codes, at any IUPAC rate, without modifying the tool.

\FloatBarrier

\subsection*{GenZ Boosts Compression Performance}
\label{sec:boost}

\begin{figure}[!b]
  \centering
  \includegraphics[width=0.8\textwidth]{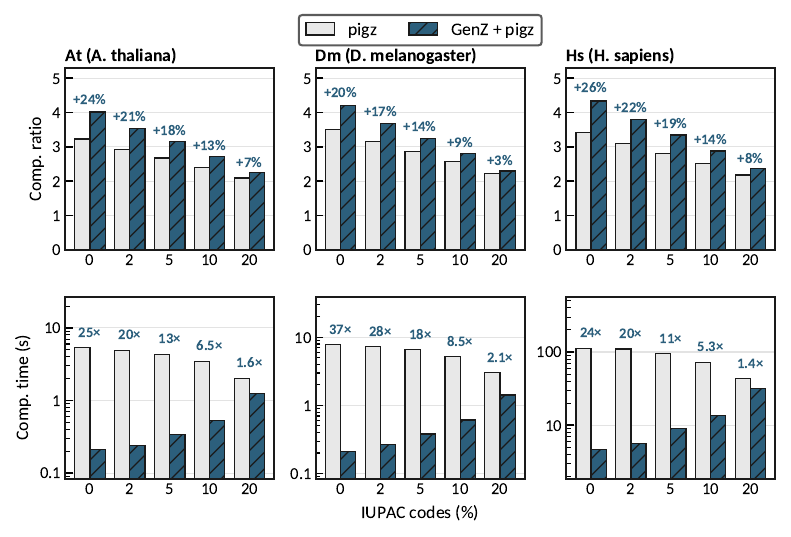}
  \caption{Compression ratio (top) and compression time (bottom, log scale) of pigz and GenZ+pigz on the FASTA genomes at IUPAC rates 0--20\%. Labels give the ratio gain and the speedup of GenZ+pigz over pigz.}
  \label{fig:merged_fasta}
\end{figure}
\cref{fig:iupac_all} shows how each tool's compression ratio and time change when it compresses the GenZ-encoded file instead of the original. 1)~On the original files, GenZ leaves the compression ratio of every tool on the FASTQ read sets unchanged (change $-$0.1 to 0.0\%) and raises it on the soft-masked FASTA genomes by up to 8\%, as GenZ moves lowercase runs into its tags file. 2)~On the IUPAC copies, the ratio of the FASTA tools changes by $-$11 to +10\% and that of pigz on the read sets by $-$6 to 0\%, while the ratio of ReNANO, FASTR, SPRING, and LEON drops by -4--51\%. This drop is the cost of keeping every IUPAC code: the GenZ output includes the tags file, which grows with the IUPAC rate, whereas ReNANO, LEON, and FASTR on their own lose the IUPAC codes (\cref{sec:lossless}). 3)~GenZ encodes and decodes at 404--577\,MB/s. On the inputs of 1\,GB and more, encoding and decoding take only 2--26\% of the compression and decompression time of pigz, SPRING, CoLoRd, and JARVIS3, and 1--138\% of that of the faster specialized tools (NAF, FFC, ReNANO, LEON, and FASTR).

On the FASTQ IUPAC copies, SPRING is the most compact lossless tool without GenZ. With GenZ, ReNANO after GenZ encoding provides 83--97\% of that ratio with 2.5--4.7$\times$ less time; GenZ+pigz provides 76--85\% of that ratio with 2.1--6.4$\times$ less time; FASTR after GenZ encoding provides 78--88\% of that ratio with 1.9--4.3$\times$ less time.

Overall, GenZ improves the compression ratio and execution time of general-purpose compression tools, and allows fast specialized tools to replace slower ones on data with IUPAC codes.

\subsection*{GenZ Works at Any IUPAC Rate}
\label{sec:iupac}

\cref{fig:merged_fasta} and Tables S4--S5 show how GenZ+pigz behaves as the IUPAC rate grows. First, GenZ+pigz provides a higher compression ratio than pigz in 40 of 45 cases, including every case on the FASTA genomes, the Illumina read sets, and the PacBio HiFi read sets (except HF-2 at 20\%, $-$0.3\%). Second, the ratio gain of GenZ+pigz decreases as the IUPAC rate increases, from 6--70\% on the original files to $-$6 to +24\% at 20\%, as GenZ stores each IUPAC code in its exception list. On the ONT read sets, GenZ+pigz provides a $-$6 to 0\% different ratio at 10--20\%. Third, GenZ+pigz compresses faster than pigz in 44 of 45 cases, by 1.4--37.3$\times$; the only exception is IL-1 at 20\% (0.5$\times$). Finally, every other tool also compresses the IUPAC copies after GenZ encoding (Tables S4--S5).

\FloatBarrier

\section{Conclusion}
We introduced GenZ, a preprocessing step that makes existing FASTA, FASTQ, FASTR compressors lossless on data with IUPAC codes. All experiments pipeline GenZ and the downstream compressor as separate processes with intermediate files written to disk; a tighter integration that streams GenZ output directly into the compressor would eliminate these I/O round trips and further reduce both runtime and storage overhead.

\FloatBarrier
\begin{credits}
\subsubsection{\ackname} MA acknowledges funding support from Georgia State University (GSU), comprising a startup fund jointly provided by the Department of Computer Science and the College of Arts and Sciences, and a Faculty Internal Grant (FIG). MA also acknowledges an industrial grant from Advanced Micro Devices (AMD), Inc.

%\subsubsection{\discintname} The authors have no other competing interests to declare that are relevant to the content of this article.
\end{credits}
\bibliographystyle{splncs04}
\bibliography{refs}

\end{document}